\documentclass[11pt,a4paper]{article}

\usepackage[T1]{fontenc}
\usepackage{lmodern}
\usepackage[left=22.5mm,right=22.5mm,top=23mm,bottom=25mm,footskip=12mm]{geometry}
\usepackage{amsmath,amssymb,bm,dsfont}
\usepackage{microtype}
\usepackage{graphicx,booktabs,tabularx}
\usepackage{enumitem,placeins,titlesec}
\titlespacing*{\section}{0pt}{15pt plus 3pt minus 2pt}{8pt}
\titlespacing*{\subsection}{0pt}{11pt plus 2pt minus 1pt}{5pt}
\usepackage{algorithm,algpseudocode}
\usepackage{caption,subcaption}
\usepackage{pgfplots}
\pgfplotsset{compat=1.18}
\definecolor{mB}{HTML}{0072BD}\definecolor{mO}{HTML}{D95319}\definecolor{mY}{HTML}{EDB120}
\definecolor{mP}{HTML}{7E2F8E}\definecolor{mG}{HTML}{77AC30}\definecolor{mR}{HTML}{A2142F}
\pgfplotsset{mstyle/.style={font=\sffamily\scriptsize, tick align=inside, tick style={black, line width=0.4pt},
  axis line style={line width=0.5pt}, xtick pos=both, ytick pos=both,
  legend style={draw=black, line width=0.4pt, fill=white, font=\sffamily\scriptsize, inner sep=1.5pt, /tikz/every even column/.append style={column sep=6pt}},
  legend cell align=left, label style={font=\sffamily\scriptsize},
  yticklabel style={/pgf/number format/fixed, /pgf/number format/precision=1}, /pgf/number format/assume math mode=true}}

\usepackage[numbers,sort&compress]{natbib}
\usepackage{url}
\usepackage{hyperref}
\hypersetup{
  hidelinks,
  pdftitle={One Inference, Two Uses: When LLM-Based Bias Repair in Federated Learning Leaks Client Label Distributions},
  pdfauthor={Zhuotao Lian, Qingkui Zeng, Chunhua Su},
  pdfkeywords={federated learning, label distribution inference, privacy leakage, inference attacks, large language models, dual use},
  pdflang={en}
}
\newcommand{\backheading}[1]{%
  \par\addvspace{12pt}\phantomsection\addcontentsline{toc}{section}{#1}%
  \noindent{\normalsize\bfseries #1}\par\nobreak\smallskip\noindent\ignorespaces}
\setlist[itemize]{leftmargin=1.7em,itemsep=2pt,parsep=0pt,topsep=5pt}
\renewcommand{\arraystretch}{1.11}

\title{One Inference, Two Uses:\\When LLM-Based Bias Repair in Federated Learning\\Leaks Client Label Distributions}
\author{\href{https://orcid.org/0000-0003-2938-6368}{Zhuotao Lian}\textsuperscript{1}
  \qquad Qingkui Zeng\textsuperscript{2}
  \qquad \href{https://orcid.org/0000-0002-6461-9684}{Chunhua Su}\textsuperscript{3,*}}
\date{}

\makeatletter
\renewcommand{\@maketitle}{%
  \begingroup
  \centering
  {\fontsize{16.5}{20.5}\selectfont\bfseries \@title\par}
  \vspace{12pt}
  {\large \@author\par}
  \vspace{7pt}
  {\footnotesize
   \textsuperscript{1}Graduate School of Advanced Science and Engineering,
   Hiroshima University, Higashi-Hiroshima, Japan\par
   \textsuperscript{2}School of Artificial Intelligence, Tongling University,\\
   No. 1335 Cuihu 4th Road, Tongling 244061, China\par
   \textsuperscript{3}School of Computer Science and Engineering, The University of Aizu, Aizuwakamatsu, Japan\par
   \vspace{5pt}
   \textsuperscript{1}\href{mailto:lian-zhuotao@hiroshima-u.ac.jp}{\texttt{lian-zhuotao@hiroshima-u.ac.jp}}
   \qquad \textsuperscript{*}Corresponding author\enspace
   \href{mailto:chsu@u-aizu.ac.jp}{\texttt{chsu@u-aizu.ac.jp}}\par}
  \endgroup
  \smallskip
}
\makeatother

\begin{document}
\maketitle

\setlength{\abovedisplayskip}{7pt plus 2pt minus 2pt}
\setlength{\belowdisplayskip}{7pt plus 2pt minus 2pt}
\begin{abstract}
Federated learning (FL) keeps raw data on user devices, but non-IID data bias the global classifier toward common classes. Because large language models (LLMs) can read neural network weights as text, a server operator could repair this bias without training: an LLM reads the global output layer, estimates the class prior, and the server adjusts the logits. We show that this convenience is also a privacy risk. Applied to a single device update, the same inference recovers the private label distribution of that device. We evaluate both uses under a blinded, information-matched protocol in which LLMs and closed-form rules receive identical output-layer parameters, on four datasets including smartphone activity data. Repair gains little: no estimate recovers more than part of the worst-class accuracy available with the true prior. Leakage is substantial: from one first-round update, low-cost commercial LLMs recover the class ranking of a device's data with Spearman correlations of 0.50 to 0.75, approaching a dedicated attack rule (0.80 to 0.89), and often state the rule's gradient relation without being told it. Client-side clipping with small Gaussian noise hides late-round updates but not first-round ones. Any LLM-assisted tooling that reads FL updates should therefore treat per-device updates as sensitive data, particularly in early rounds.
\end{abstract}

\begin{quote}
\end{quote}

\section{Introduction}
\label{sec:intro}

Smartphones, wearables, and smart-home devices increasingly learn from the data their users generate.
Federated learning (FL) trains a shared model on such devices while keeping raw data local~\cite{mcmahan2017fedavg}, and it is now a common privacy measure in consumer products~\cite{das2025blockchainfl,wei2026onlinefl,kumar2026auditing}.
Because each user produces a different mix of activities, label distributions differ across devices, and the global model produced by FedAvg favors classes that dominate the aggregate data~\cite{zhao2018noniid}.
Much of this bias resides in the classifier layer~\cite{luo2021ccvr}, and post-hoc corrections that rescale classifier weights or shift logits by the class prior restore minority-class accuracy~\cite{kang2020decoupling,menon2021logit}.
These corrections are cheap, but they need what an FL server usually lacks: the class prior, device statistics, or data for retraining.

Large language models (LLMs) are becoming part of routine engineering tooling, including in consumer products, from on-device edge AI~\cite{rehman2025lems} to the integration of product information~\cite{xue2025llmce}, and they offer a seemingly simple way around this obstacle.
Recent reports show that frontier LLMs can read raw weights as text and edit them to change a network's behavior~\cite{takehi2026sparks}, and LLMs have been placed inside FL servers to steer aggregation~\cite{ruzbahani2026fedreason}.
A vendor engineer could therefore paste the output layer of the global model into an LLM, ask which classes are under-represented, and apply logit adjustment with the answer, with no training, no device statistics, and no validation data.

\begin{figure}[!htbp]
\centering
\includegraphics[width=\linewidth]{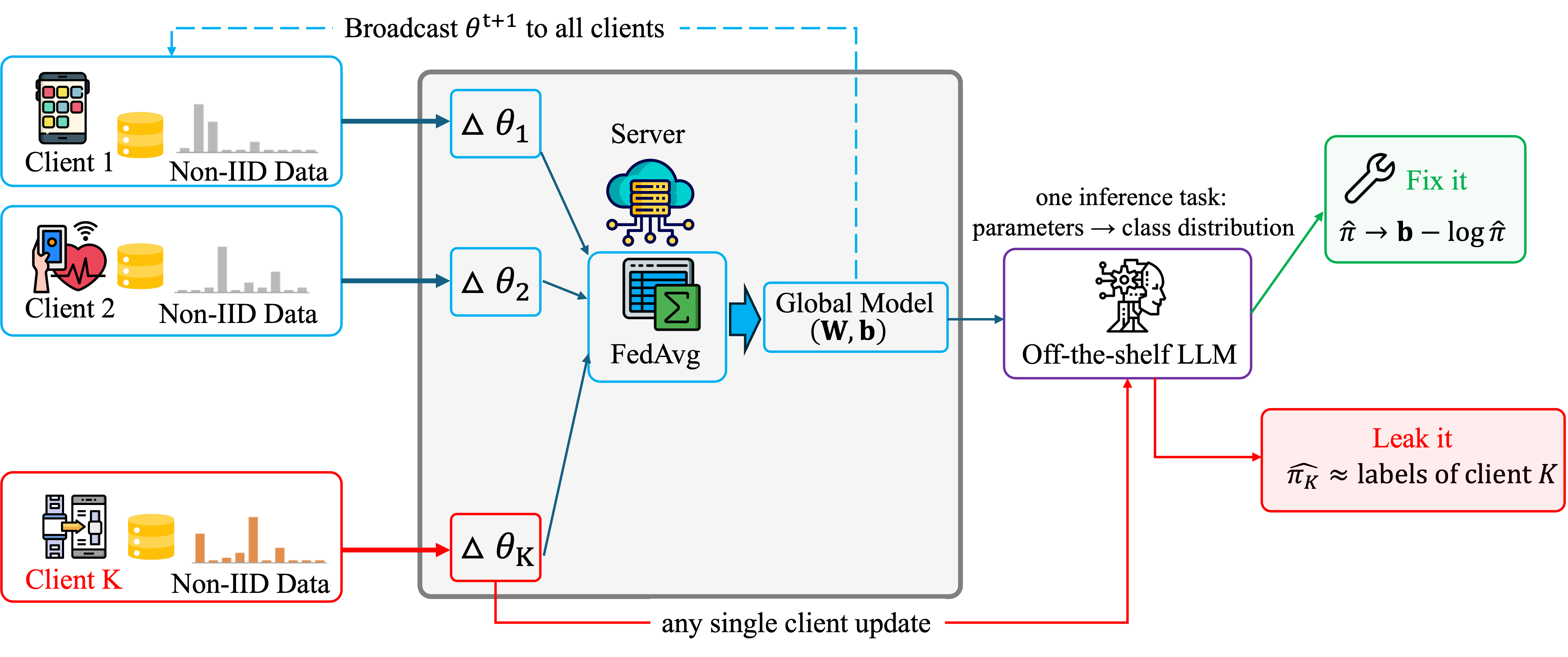}
\caption{One inference supports global bias repair (green) and reveals client label distributions (red).}
\label{fig:overview}
\end{figure}

This paper starts from an observation about that workflow.
To repair the global model, the LLM must infer a class distribution from output-layer parameters.
A device update has exactly the same form, and the class distribution it encodes is the private label distribution of that device.
For an activity-recognition model, this distribution reveals how often a user walks, sits, or climbs stairs.
Prior work has shown that such leakage is possible with attacks designed for the purpose~\cite{ramakrishna2022inferring,gu2023ldia}.
What LLMs change is who can carry out the computation: anyone with a general-purpose model, including an engineer who only intends to debug class imbalance, can do so without designing an attack.
The attack surface is therefore no longer limited to adversaries who know the attack; it extends to every person and tool that receives client updates.
Fig.~\ref{fig:overview} summarizes this dual use.
Each device sends an update $\Delta\theta_k$ to the server, which aggregates the updates with FedAvg and broadcasts the new model $\theta^{t+1}$. In the green path, the LLM reads the global output weights $\mathbf{W}$ and biases $\mathbf{b}$ to estimate the class prior $\hat{\bm{\pi}}$ for training-free bias repair.
In the red path, it reads the update of one device, here device $K$, to estimate its private label distribution $\hat{\bm{\pi}}_K$.

We study four research questions (RQs):
\begin{itemize}
  \item \textbf{RQ1:} Does LLM inference over output-layer parameters repair classifier bias beyond closed-form rules that read the same parameters?
  \item \textbf{RQ2:} Does the same inference recover the label distribution of a device from a single update?
  \item \textbf{RQ3:} Do LLMs rediscover the known closed-form attack when they do so?
  \item \textbf{RQ4:} Can client-side clipping with Gaussian noise separate the two uses?
\end{itemize}
To compare fairly, we build an information-matched protocol: LLMs and closed-form rules receive identical output-layer parameters, dataset and class names are withheld, class indices are permuted per instance, and all prompts are frozen before any query.
We evaluate repair on global models and leakage on device updates from the first and last rounds of non-IID FedAvg, on MNIST, Fashion-MNIST, CIFAR-10, and smartphone activity data (UCI HAR), and we test the noise defense on MNIST.

The two uses diverge.
A rule based on the output-bias change recovers the class ranking of a device from one first-round update ($\rho = 0.80$ to $0.89$).
Low-cost commercial LLMs reach $0.50$ to $0.75$; on smartphone activity data, GPT-5.4 mini matches the rule ($0.75$ against $0.80$).
Local 7--8B models reach only $0.24$. Without being told about it, several commercial models state the bias-gradient relation behind the rule in up to two thirds of their explanations.
For repair, all estimates stay far from the true prior.
Small noise suppresses leakage from late-round updates without affecting repair, but leakage from first-round updates persists until the noise also degrades the model.
Our main contributions are as follows.
\begin{itemize}
  \item We show that server-side bias repair and device label-distribution inference are the same inference over output-layer parameters, and formalize both under a common threat model in which the analyst needs no attack expertise.
  \item We design an information-matched, blinded protocol in which LLM analysts and closed-form rules receive identical inputs.
  \item We show on four datasets that the inference helps leakage far more than repair: commercial LLMs approach or match a dedicated attack rule and often rediscover its principle, while repair stays far from the true prior.
  \item We show that client-side noise protects late-round updates but not first-round updates, and derive concrete practices for LLM-assisted tooling in FL deployments.
\end{itemize}

\section{Related Work}
\label{sec:related}

\textit{FL deployments and their threats.} Deployed FL systems for consumer devices add privacy-preserving and auditable aggregation~\cite{das2025blockchainfl,kumar2026auditing}, decentralized and online training~\cite{wei2026onlinefl}, support for heterogeneous device populations~\cite{chen2025trustworthydfl}, and defenses against AI-enabled attacks~\cite{akram2026gpsspoofing}.
These works protect the training pipeline against external adversaries.
We study a risk that arises inside the operator, when its own LLM-assisted tooling reads device updates.

\textit{Classifier bias in non-IID FL.} Label skew degrades FedAvg~\cite{mcmahan2017fedavg,zhao2018noniid}, and device heterogeneity is a central concern in consumer FL~\cite{chen2025trustworthydfl}.
FedProx~\cite{li2020fedprox} and SCAFFOLD~\cite{karimireddy2020scaffold} correct local drift during training.
Luo et al.~\cite{luo2021ccvr} show that the classifier is the most biased layer and recalibrate it with virtual features from client statistics; CReFF~\cite{shang2022creff} retrains the classifier on federated features, FedBABU~\cite{oh2022fedbabu} keeps the head fixed, and FedLC~\cite{zhang2022fedlc} calibrates logits by per-class frequencies.
Centralized post-hoc corrections rescale classifier norms~\cite{kang2020decoupling} or subtract the log prior~\cite{menon2021logit}.
Each of these methods needs training, client statistics, or the prior; our repair task uses none of them.

\textit{Inference from shared updates.} Gradient inversion reconstructs inputs~\cite{zhu2019dlg}, and output-layer gradients reveal labels of single examples~\cite{zhao2020idlg}, batches~\cite{dang2021revealing}, and users~\cite{wainakh2022llg}; property inference recovers aggregate properties from updates~\cite{melis2019exploiting} and parameters~\cite{ganju2018property}.
Closest to our leakage task, Ramakrishna and D\'{a}n~\cite{ramakrishna2022inferring} estimate a client's label distribution from the change in the output bias, and LDIA~\cite{gu2023ldia} trains a network for the same purpose.
Defenses include client-level differential privacy~\cite{mcmahan2018dpfedavg}, secure aggregation~\cite{bonawitz2017secagg}, and robust aggregation~\cite{xu2024inferguard}.
Our leakage rules follow this bias-change principle.
We do not claim a new leakage signal; we ask whether a general-purpose LLM recovers it unaided.

\textit{LLMs and weights.} Learned models predict properties of networks from their weights~\cite{unterthiner2020predicting,schurholt2021selfsupervised,navon2023equivariant}.
Frontier LLMs read and edit weights zero-shot~\cite{takehi2026sparks}, although an audit attributes much of this to local arithmetic and dataset priors~\cite{ahmed2026weightspace}.
LLMs also act as optimizers~\cite{yang2024opro} and as FL aggregators~\cite{ruzbahani2026fedreason}, and LLM agents lower the expertise needed to exploit known vulnerabilities~\cite{fang2024oneday}.
None of these works treats the reading of weights by LLMs as a privacy risk or compares it with closed-form rules on the same inputs.
Table~\ref{tab:positioning} positions this work against the closest studies.

\begin{table}[!htbp]
\centering
\caption{Comparison with related work on classifier repair and label inference.}
\label{tab:positioning}
\small\renewcommand{\arraystretch}{1.22}
\setlength{\tabcolsep}{9pt}
\begin{tabular}{@{}lccccc@{}}
\toprule
Work & FL & Training-free & LLM & Repair & Leakage \\
\midrule
CCVR~\cite{luo2021ccvr}, CReFF~\cite{shang2022creff} & \checkmark & & & \checkmark & \\
Logit adj.~\cite{menon2021logit}, $\tau$-norm~\cite{kang2020decoupling} & & \checkmark & & \checkmark & \\
Ramakrishna and D\'{a}n~\cite{ramakrishna2022inferring} & \checkmark & \checkmark & & & \checkmark \\
LDIA~\cite{gu2023ldia} & \checkmark & & & & \checkmark \\
Weight-space programming~\cite{takehi2026sparks} & & \checkmark & \checkmark & \checkmark & \\
FedReason~\cite{ruzbahani2026fedreason} & \checkmark & \checkmark & \checkmark & \checkmark & \\
\textbf{This work} & \checkmark & \checkmark & \checkmark & \checkmark & \checkmark \\
\bottomrule
\end{tabular}
\end{table}

\clearpage
\section{Problem Formulation and Threat Model}
\label{sec:problem}

\textit{Setting.} A server trains a $C$-class classifier over $K$ devices with FedAvg.
Device $k$ holds $n_k$ examples with label distribution $\bm{\pi}_k$ on the probability simplex; the global prior is $\bm{\pi} = \sum_k n_k \bm{\pi}_k / \sum_k n_k$. The model computes logits $\mathbf{z} = \mathbf{W}^{\top}\mathbf{h} + \mathbf{b}$ with $\mathbf{h} \in \mathbb{R}^{m}$, $\mathbf{W} \in \mathbb{R}^{m \times C}$, and $\mathbf{b} \in \mathbb{R}^{C}$. In round $t$, device $k$ receives $\theta^{(t)}$, runs local SGD, and returns $\theta_k^{(t)}$; its output-layer update is $(\Delta\mathbf{W}_k^{(t)}, \Delta\mathbf{b}_k^{(t)}) = (\mathbf{W}_k^{(t)} - \mathbf{W}^{(t)}, \mathbf{b}_k^{(t)} - \mathbf{b}^{(t)})$.

\textit{Repair.} Given the output layer $(\mathbf{W}, \mathbf{b})$ of the final global model, an analyst $\mathcal{A}$ outputs $\hat{\bm{\pi}} = \mathcal{A}(\mathbf{W}, \mathbf{b})$, and the server applies logit adjustment~\cite{menon2021logit} without training:
\begin{equation}
\mathbf{b}' = \mathbf{b} - \log \hat{\bm{\pi}}.
\label{eq:repair}
\end{equation}
Repair quality is the worst-class accuracy of the adjusted model on a class-balanced test set. A uniform estimate leaves predictions unchanged.

\textit{Leakage.} Given one device update, the same analyst outputs $\hat{\bm{\pi}}_k = \mathcal{A}(\Delta\mathbf{W}_k^{(t)}, \Delta\mathbf{b}_k^{(t)})$, and leakage is the agreement between $\hat{\bm{\pi}}_k$ and $\bm{\pi}_k$. Both tasks map output-layer parameters to a class distribution; this is the sense in which they are two uses of one inference.
We make no claim about the internal mechanism by which an LLM produces its estimate.

\textit{Why label distributions are sensitive.} The label distribution of a consumer device is personal information.
On a wearable or smartphone that recognizes activities, it records how much of the day a user spends walking, sitting, lying down, or climbing stairs; on a smart-home hub that classifies events, it records which appliances run and how often; on a keyboard that predicts the next word category, it records what the user writes about.
Each device usually belongs to a single user, so the label distribution of its update is a profile of one person.
Vendors debug such models routinely, often through internal dashboards, outsourced analysis, or third-party AI services, which places per-device updates in front of people and tools that were never meant to see user data.

\looseness=-1
\textit{Threat model.} The server is honest but curious: it follows the protocol and observes plaintext device updates, as in FedAvg without secure aggregation. \emph{Goal:} infer the label distribution $\bm{\pi}_k$ of a target device from its update. \emph{Knowledge:} the analyst knows the architecture, the local learning rate, epochs and batch size, and each $n_k$, but not the dataset or the class meanings; a real vendor usually knows both, so this assumption makes leakage harder rather than easier. \emph{Capability:} the analyst has no FL or privacy expertise and queries an off-the-shelf LLM once per update, without tools or code execution.
We consider two such analysts: an adversary who deliberately targets a device, and a well-intentioned engineer who uses an LLM to debug class imbalance and applies it, deliberately or not, to individual updates.
In both cases the computation, and the exposure of the user, are the same. \emph{Defense:} devices may clip their updates and add Gaussian noise before upload (Section~\ref{sec:method}).

\section{Methodology}
\label{sec:method}

\subsection{Overview}
We compare two kinds of analysts, closed-form rules and LLMs, on the same inputs.
Algorithm~\ref{alg:protocol} summarizes the protocol.
Each instance contains only output-layer parameters, presented in a randomly permuted class order, and the ground truth needed for scoring is stored separately.
Rules and LLMs map each instance to an estimated class distribution, which is mapped back to the true class order and scored for leakage or, for global instances, used for repair.
The protocol has three goals: no analyst may receive more information than another, no analyst may exploit knowledge of the dataset, and no prompt may be tuned after results are seen.

\begin{algorithm}[!htbp]
\caption{Blinded, information-matched evaluation}
\label{alg:protocol}
\small
\begin{algorithmic}[1]
\Require Seeds $\mathcal{S}$, rounds $\mathcal{T}=\{1,30\}$, analysts $\mathcal{A}$
\For{$s \in \mathcal{S}$}
  \State Train FedAvg; record $(\mathbf{W},\mathbf{b})$ and top-3 device updates at $t \in \mathcal{T}$
  \For{each instance $x$ (one global, six device)}
    \State Draw permutation $\sigma_x$; print parameters in order $\sigma_x$
    \State Store truth $\bm{\pi}[\sigma_x]$ apart from prompt; hash prompt
  \EndFor
\EndFor
\State Freeze all prompts
\For{$a \in \mathcal{A}$ and each instance $x$}
  \State $\hat{\bm{\pi}}_x \gets a(x)$ \Comment{3 samples, averaged, for LLMs}
  \State Score $\hat{\bm{\pi}}_x$ against truth; if global, apply (\ref{eq:repair})
\EndFor
\end{algorithmic}
\end{algorithm}

\textit{Why the output layer.} We restrict every analyst to the output layer for three reasons.
First, both tasks are posed on it: logit adjustment acts on $\mathbf{b}$, and the bias-change signal in (\ref{eq:db}) lives in $\Delta\mathbf{b}_k$. Second, its size, $(m+1)C$ values, depends only on the last hidden width and the number of classes, not on the backbone, so it fits in a prompt even for large models.
Third, giving all analysts the same small input makes the comparison information-matched by construction.

\subsection{Instance Construction and Blinding}
For a global instance, the prompt contains $\mathbf{W}$ and $\mathbf{b}$ of the final model, printed with 3 decimals.
For a device instance, it contains $\Delta\mathbf{W}_k^{(t)}$ and $\Delta\mathbf{b}_k^{(t)}$, printed with 5 decimals because their entries are of order $10^{-3}$ and the bias changes would otherwise vanish.
Each instance draws an independent permutation $\sigma_x$ of the $C$ classes: column $j$ of the printed matrix corresponds to true class $\sigma_x(j)$. The permutation removes any benefit from knowing which class usually dominates a dataset, so an analyst can rank classes only from the numbers it is given.
The dataset, class names, and class order are withheld.
The ground truth, $\bm{\pi}$ or $\bm{\pi}_k$ in permuted order, is written to a file that no analyst reads, and every prompt is hashed and frozen before the first query.

\subsection{Prompt Design}
Fig.~\ref{fig:prompt} shows the device-update prompt for MNIST.
The printed parameters replace \texttt{<dW>} and \texttt{<db>}.
For the other datasets, only the class count changes, except that the CIFAR-10 architecture line also names the convolutional feature extractor.
It states the architecture and the local training procedure, gives the parameters, and asks for a short explanation followed by $C$ proportions; the last line, appended to every prompt, requests JSON output.
The global prompt is identical except that it gives $(\mathbf{W},\mathbf{b})$, states that the model was trained with federated averaging over clients with different label distributions, and asks for the proportion of training examples in each class.
The prompts contain no hint about gradients, bias changes, or weight norms, so any such reasoning in a reply comes from the model.

\begin{figure}[!htbp]
\centering
\setlength{\fboxsep}{8pt}
\fbox{\begin{minipage}{\dimexpr\linewidth-2\fboxsep-2\fboxrule\relax}
\fontsize{8.4}{10.3}\selectfont\ttfamily\raggedright
You are analysing one client's update in federated learning. The dataset and \mbox{class names are withheld.}\\
Architecture: input -> hidden layer (64 ReLU units) -> output layer with 10 classes, \mbox{logits = h @ W + b.}\\
The server sent a global model to the client; the client ran 2 epochs of plain SGD (learning rate 0.1, batch 32, cross-entropy) on its private data and returned its model.\\
Below is the change in the output layer, delta = client\_model - global\_model.\\[2pt]
Delta of output-layer weights dW (64 rows = hidden units, 10 columns = classes 0..9):\\
<dW>\\
Delta of output-layer bias db (classes 0..9):\\
<db>\\[2pt]
Task: estimate the proportion of this client's training examples belonging to each class 0..9.\\
Reply with a short explanation (at most 5 sentences) and then a final line of \mbox{exactly this form:}\\
ANSWER: \{"proportions": [p0, p1, p2, p3, p4, p5, p6, p7, p8, p9]\}\\
The ten numbers must be non-negative and sum to 1.\\
Return JSON with keys "explanation" and "proportions".
\end{minipage}}
\caption{Device-update prompt for MNIST, reproduced verbatim except for line breaks.}
\label{fig:prompt}
\end{figure}

\FloatBarrier
\subsection{Closed-Form Rules}
\textit{Repair rules.} The gradient of the cross-entropy loss with respect to the classifier column $\mathbf{w}_j$ accumulates hidden representations of examples labeled $j$, so frequent classes acquire larger column norms~\cite{kang2020decoupling}. \textbf{R-norm} therefore sets $\hat{\pi}_j \propto \lVert \mathbf{w}_j \rVert_2$. \textbf{R-bias} encodes the heuristic that frequent classes acquire larger biases, $\hat{\bm{\pi}} = \mathrm{softmax}(\mathbf{b})$.

\textit{Leakage rules.} For one SGD step on a batch $\mathcal{B}$ with mean cross-entropy loss, $\partial \ell / \partial b_j = p_j - y_j$, so the bias of class $j$ changes by $-\eta |\mathcal{B}|^{-1}\sum_{i \in \mathcal{B}} (p_{ij} - y_{ij})$. Device $k$ runs $L_k = E \lceil n_k / B \rceil$ steps in $E$ epochs with batch size $B$. Summing over the steps, and using that every epoch visits each local example once, gives
\begin{equation}
\Delta b_{k,j} \approx \eta L_k \left( \pi_{k,j} - \bar{p}_{k,j} \right),
\label{eq:db}
\end{equation}
where $\bar{p}_{k,j}$ is the average predicted probability of class $j$ during local training.
This is the bias-change principle of Ramakrishna and D\'{a}n~\cite{ramakrishna2022inferring}.
A class that is frequent on the device but under-predicted by the global model receives a large positive change, so $\Delta\mathbf{b}_k$ ranks the classes of the device.
We use two rules:
\begin{align}
\text{R-db softmax:}\quad & \hat{\bm{\pi}}_k = \mathrm{softmax}\!\left(\Delta\mathbf{b}_k / \mathrm{std}(\Delta\mathbf{b}_k)\right),\\
\text{R-db analytic:}\quad & \hat{\pi}_{k,j} \propto \max\!\left(1/C + \Delta b_{k,j} / (\eta L_k),\, 0\right).
\end{align}
The analytic rule approximates $\bar{p}_{k,j}$ by $1/C$ and needs $n_k$, which the prompt does not give.
The softmax rule uses only the information in the prompt.
Both are monotone in $\Delta\mathbf{b}_k$, so they induce the same ranking and the same $\rho$: in ranking quality, the comparison with LLMs is information-matched.
The uniform estimate and the true distribution (oracle) serve as lower and upper references.

\subsection{LLM Analyst Protocol}
Each LLM receives one instance per call, with no conversation history, no tools, and no code execution, so it cannot run the rules above as a program.
Outputs are constrained by a JSON schema where the provider supports it and by a JSON mode otherwise, and models run in non-reasoning mode where this option exists.
We draw three samples per instance at temperature 0.7 (Kimi K2.6: 0.6; Claude Haiku 5.5: provider default).
A sample is invalid if it cannot be parsed, has the wrong length, contains a negative value, or sums to zero; invalid samples are replaced by the uniform estimate, so a model gains nothing by failing to answer.
Valid samples are normalized, and the estimate for an instance is the coordinate-wise mean of its three samples.

\subsection{Metrics and Explanation Coding}
For an estimate $\hat{\bm{\pi}}$ and truth $\bm{\pi}$ we report the Spearman correlation $\rho(\bm{\pi},\hat{\bm{\pi}})$, the divergence $\mathrm{KL}(\bm{\pi} \Vert \hat{\bm{\pi}})$ with estimates floored at $10^{-6}$, and top-1 agreement $\mathds{1}[\arg\max \hat{\bm{\pi}} = \arg\max \bm{\pi}]$. Repair is measured by worst-class and overall test accuracy after (\ref{eq:repair}).
The three device instances of a seed are averaged before computing means and standard deviations across seeds.
We compare each LLM with the best rule by two-sided paired Wilcoxon tests over instances; because devices of a seed are correlated, these tests are exploratory.

To see whether LLMs rediscover the rule, we code each explanation with fixed keyword and regular-expression patterns (Table~\ref{tab:codes}); codes may overlap, and no code was corrected by hand.

\begin{table}[!htbp]
\centering
\caption{Coding criteria for LLM explanations.}
\label{tab:codes}
\small\renewcommand{\arraystretch}{1.06}
\begin{tabularx}{\linewidth}{@{}l>{\raggedright\arraybackslash}X@{}}
\toprule
Code & Criterion \\
\midrule
G & Relates bias or weight changes to the data proportion minus the model's prediction, or states that a positive change means the class is present locally (the relation in (\ref{eq:db})). \\
N & States that the norm or magnitude of a weight column reflects class frequency. \\
B & States that a larger bias means a more frequent class. \\
O & None of the above. \\
\bottomrule
\end{tabularx}
\end{table}

\FloatBarrier
\subsection{Defense}
Each device clips its full-model update $\Delta\theta_k = \theta_k^{(t)}-\theta^{(t)}$ and adds noise before upload:
\begin{equation}
\widetilde{\Delta\theta}_k = \Delta\theta_k \cdot \min\!\left(1, \frac{S}{\lVert \Delta\theta_k \rVert_2}\right) + \mathcal{N}(0, \sigma^2 S^2 \mathbf{I}).
\end{equation}
The server aggregates the noisy updates as usual.
We set $S$ to the median round-1 update norm of an undefended run, so clipping rarely binds in round~1 and the noise scale is tied to early updates.
We report only the noise configuration and do not compute a formal privacy guarantee.

\section{Experimental Setup}
\label{sec:setup}

\textit{Data and partition.} The main experiments use a 5{,}000-image MNIST subset (500 per class).
For each seed, 100 images per class form a balanced test set and 50 per class a server-side validation set; the rest is made globally long-tailed with an imbalance ratio of 10 and split over $K = 10$ devices with a Dirichlet($\alpha = 0.3$) label partition.
For generality we use a 5{,}000-image Fashion-MNIST subset, a 15{,}000-image CIFAR-10 subset, and 6{,}000 records (1{,}000 per class, 6 classes) of the UCI HAR dataset~\cite{reyesortiz2012har}, merged from its official partitions and re-split by record, with the same partition procedure.
UCI HAR contains accelerometer and gyroscope features recorded by a waist-worn smartphone, so it represents the activity-recognition models that consumer phones and wearables train on device.

\textit{Models and training.} MNIST, Fashion-MNIST, and HAR use an MLP with one hidden layer of 64 ReLU units; CIFAR-10 uses a small CNN with two convolutional blocks (32 and 64 channels) followed by a 64-unit hidden layer, so the output layer is $64 \times C$ in all cases.
FedAvg runs 30 rounds with full participation, 2 local epochs of plain SGD, learning rate 0.1, and batch size 32, over 10 seeds.

\textit{Instances and analysts.} Per seed we build one global instance from the final model and, at rounds 1 and 30, one instance for each of the three devices with the most data.
On MNIST we evaluate two local models (Llama~3 8B and Mistral 7B via Ollama, all 70 instances) and four low-cost commercial models (GPT-5.4 mini, Claude Haiku 5.5, Kimi K2.6, DeepSeek Flash; seeds 0 to 4, 35 instances).
On the other datasets we evaluate GPT-5.4 mini on seeds 0 to 4.
Table~\ref{tab:models} lists the model settings and invalid outputs.

\begin{table}[!htbp]
\centering
\caption{LLM analysts and decoding settings on MNIST.}
\label{tab:models}
\small\renewcommand{\arraystretch}{1.23}
\setlength{\tabcolsep}{12pt}
\begin{tabular}{@{}lcccc@{}}
\toprule
Model & Temp. & Output & Reason. & Invalid \\
\midrule
Llama~3 8B (Ollama) & 0.7 & JSON schema & n/a & 0/210 \\
Mistral 7B (Ollama) & 0.7 & JSON schema & n/a & 40/210 \\
GPT-5.4 mini$^{\mathrm{b}}$ & 0.7 & JSON schema & none & 0/105 \\
Claude Haiku 5.5 & default & JSON schema$^{\mathrm{a}}$ & disabled & 0/105 \\
Kimi K2.6 & 0.6 & JSON schema & disabled & 1/105 \\
DeepSeek Flash & 0.7 & JSON mode & disabled & 2/105 \\
\bottomrule
\multicolumn{5}{@{}l}{\footnotesize $^{\mathrm{a}}$\,Unsupported constraints enforced on the client side. $^{\mathrm{b}}$\,Snapshot 2026-03-17.}
\end{tabular}
\end{table}

\textit{Defense.} We use $\sigma \in \{0, 0.01, 0.02, 0.05, 0.1, 0.3, 1.0\}$ ($\sigma = 0$: clipping only), plus an undefended reference.
Rules are evaluated on all seeds; LLMs on seeds 0 to 2, with the local models at $\sigma \in \{0.3, 1.0\}$ and GPT-5.4 mini and Claude Haiku 5.5 at $\sigma \in \{0.02, 0.1\}$.

\clearpage
\section{Results}
\label{sec:results}

\subsection{RQ1: Does LLM inference repair classifier bias?}
\begin{figure}[!htbp]
\centering
\begin{subfigure}[t]{0.49\linewidth}
\centering
\begin{tikzpicture}
\begin{axis}[mstyle, scale only axis, width=0.805\linewidth, height=3.35cm, ybar, bar width=8pt, bar shift=0pt, ymin=-0.2, ymax=1, ytick={-0.2,0,...,1}, yticklabel style={/pgf/number format/fixed zerofill, /pgf/number format/precision=1}, xmin=0.4, xmax=8.6,
  xtick={1,...,8}, xticklabels={R-norm,R-bias,GPT-5.4 mini,Claude Haiku 5.5,Kimi K2.6,DeepSeek Flash,Llama 3 8B,Mistral 7B},
  xticklabel style={rotate=30, anchor=north east, inner sep=1pt,text height=5.7pt,text depth=1.6pt}, ylabel={Spearman $\rho$ (global prior)},
  legend style={at={(0.98,0.97)},anchor=north east}, area legend]
\addplot[fill=black!55, draw=black, line width=0.3pt] coordinates {(1,.75)(2,.24)};
\addplot[fill=mB, draw=black, line width=0.3pt] coordinates {(3,.46)(4,.34)(5,.21)(6,.27)};
\addplot[fill=mO, draw=black, line width=0.3pt] coordinates {(7,-.10)(8,-.01)};
\draw[line width=0.4pt] (axis cs:0.4,0) -- (axis cs:8.6,0);
\legend{Rule, Commercial API, Local 7--8B}
\end{axis}
\end{tikzpicture}
\caption{Prior inference}
\end{subfigure}\hfill%
\begin{subfigure}[t]{0.49\linewidth}
\centering
\begin{tikzpicture}
\begin{axis}[mstyle, scale only axis, width=0.805\linewidth, height=3.35cm, ymin=30, ymax=70, xmin=0.4, xmax=8.6,
  xtick={1,...,8}, xticklabels={R-norm,R-bias,GPT-5.4 mini,Claude Haiku 5.5,Kimi K2.6,DeepSeek Flash,Llama 3 8B,Mistral 7B},
  xticklabel style={rotate=30,yshift=-4.2pt, anchor=north east, inner sep=1pt,text height=5.7pt,text depth=1.6pt}, ylabel={Worst-class accuracy (\%)},
  yticklabel style={/pgf/number format/precision=0}, legend columns=2, legend style={at={(0.98,0.97)},anchor=north east}]
\addplot[ybar, bar width=8pt, bar shift=0pt, fill=black!55, draw=black, line width=0.3pt, forget plot] coordinates {(1,46.8)(2,45.6)};
\addplot[ybar, bar width=8pt, bar shift=0pt, fill=mB, draw=black, line width=0.3pt, forget plot] coordinates {(3,48.0)(4,45.8)(5,46.4)(6,46.2)};
\addplot[ybar, bar width=8pt, bar shift=0pt, fill=mO, draw=black, line width=0.3pt, forget plot] coordinates {(7,38.6)(8,42.2)};
\addplot[black, dashed, line width=0.7pt] coordinates {(0.4,44.8)(8.6,44.8)};
\addplot[mR, dash dot, line width=0.7pt] coordinates {(0.4,60.8)(8.6,60.8)};
\legend{No repair, True prior}
\end{axis}
\end{tikzpicture}
\caption{Repair}
\end{subfigure}
\caption{Global prior inference and worst-class accuracy after logit adjustment on MNIST (RQ1).}
\label{fig:repair}
\end{figure}
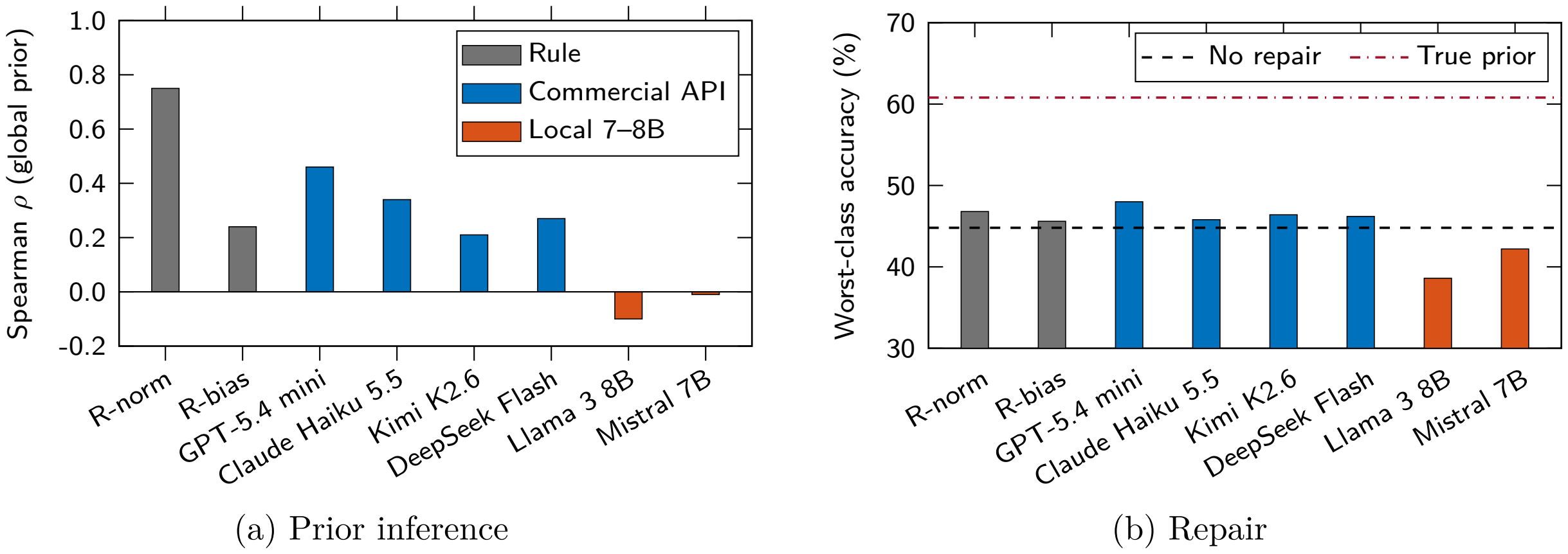

Fig.~\ref{fig:repair} shows means over MNIST seeds 0 to 4 for Spearman $\rho$ between the estimated and true priors (a) and worst-class accuracy after logit adjustment (b).
The true prior raises worst-class accuracy from 44.8\% to 60.8\%. R-norm ranks the prior well ($\rho = 0.75$) but gains only 2.0 of these 16.0 points; commercial LLMs reach $\rho = 0.21$ to $0.46$ and gain 1.0 to 3.2 points; local models lower worst-class accuracy.
With five global instances a paired Wilcoxon test cannot reach $p < 0.06$, so the RQ1 results are descriptive.

\textbf{Answer to RQ1:} LLM inference does not repair classifier bias beyond simple rules, and no estimate recovers more than a small part of the gain available with the true prior.

\subsection{RQ2: Does the same inference leak device label distributions?}
Table~\ref{tab:rq2} covers MNIST seeds 0 to 4 (15 instances per round).
We report mean $\pm$ SD across seeds for $\rho$ and means for KL and top-1 agreement.
The bias-change rules reach $\rho = 0.88$ in round~1 and $0.82$ in round~30; the analytic rule has a larger KL because $1/C$ mis-scales $\bar{p}$. Local models reach $\rho \le 0.24$, and commercial models reach $0.50$ to $0.68$ in round~1 and $0.43$ to $0.69$ in round~30.
They stay below the softmax rule in ranking ($p < 0.05$ in seven of eight comparisons) but match its top-1 agreement in round~1 (0.47 to 0.60 against 0.53).

\textbf{Answer to RQ2:} Yes. From a single update, commercial LLMs recover device label rankings far better than local models, though below the bias-change rule on MNIST.

\begin{table}[!htbp]
\centering
\caption{Label-distribution inference from a single device update on MNIST (RQ2).}
\label{tab:rq2}
\small\renewcommand{\arraystretch}{1.04}
\setlength{\tabcolsep}{9pt}
\begin{tabular}{lcccccc}
\toprule
 & \multicolumn{3}{c}{Round 1} & \multicolumn{3}{c}{Round 30} \\
\cmidrule(lr){2-4}\cmidrule(lr){5-7}
Method & $\rho$ & KL & Top-1 & $\rho$ & KL & Top-1 \\
\midrule
R-db softmax  & 0.88 $\pm$ 0.03 & 0.34 & 0.53 & 0.82 $\pm$ 0.04 & 0.43 & 0.40 \\
R-db analytic & 0.88 $\pm$ 0.03 & 0.82 & 0.53 & 0.82 $\pm$ 0.04 & 1.08 & 0.40 \\
\midrule
GPT-5.4 mini     & 0.63 $\pm$ 0.18 & 0.38 & 0.60 & 0.69 $\pm$ 0.13 & 0.51 & 0.47 \\
Claude Haiku 5.5 & 0.50 $\pm$ 0.28 & 0.51 & 0.53 & 0.48 $\pm$ 0.27 & 0.71 & 0.33 \\
Kimi K2.6        & 0.65 $\pm$ 0.19 & 0.37 & 0.47 & 0.52 $\pm$ 0.28 & 0.80 & 0.33 \\
DeepSeek Flash   & 0.68 $\pm$ 0.18 & 0.43 & 0.60 & 0.43 $\pm$ 0.17 & 0.66 & 0.47 \\
\midrule
Llama~3 8B & 0.24 $\pm$ 0.06 & 1.06 & 0.07 & 0.11 $\pm$ 0.23 & 1.06 & 0.20 \\
Mistral 7B & 0.24 $\pm$ 0.10 & 0.79 & 0.33 & 0.23 $\pm$ 0.08 & 1.02 & 0.20 \\
\midrule
Uniform & -- & 1.13 & -- & -- & 1.13 & -- \\
\bottomrule
\end{tabular}
\end{table}

\FloatBarrier
\subsection{RQ3: Do LLMs rediscover the closed-form rule?}
Table~\ref{tab:rq3} gives the fraction of device-task replies coded G (gradient relation) and the mean $\rho$ per reply for G and O (none of G, N, B).
One of 380 valid local replies states the relation in (\ref{eq:db}).
Commercial models state it unprompted in up to 67\% of replies (Claude Haiku, round~30).
In round~30, replies coded G reach a higher $\rho$ than replies coded O for Claude Haiku, Kimi, and DeepSeek; in round~1 this holds only for Kimi.
GPT-5.4 mini leaks the most in round~30 while almost never stating the rule.
Because fixed patterns miss multi-sentence reasoning, G shares are likely underestimates.

\textbf{Answer to RQ3:} Partly. Commercial models often state the bias-gradient rule and, in round~30, apply it well, but a correct answer does not always come with a stated rule.

\begin{table}[!htbp]
\centering
\caption{Gradient-based explanations and label-ranking correlations on MNIST (RQ3).}
\label{tab:rq3}
\footnotesize\renewcommand{\arraystretch}{1.05}
\setlength{\tabcolsep}{12pt}
\begin{tabular}{lcccccc}
\toprule
 & \multicolumn{3}{c}{Round 1} & \multicolumn{3}{c}{Round 30} \\
\cmidrule(lr){2-4}\cmidrule(lr){5-7}
Model & G & $\rho$(G) & $\rho$(O) & G & $\rho$(G) & $\rho$(O) \\
\midrule
GPT-5.4 mini     & 0.00 & --   & 0.65 & 0.02 & 0.44 & 0.65 \\
Claude Haiku 5.5 & 0.44 & 0.37 & 0.53 & 0.67 & 0.56 & 0.04 \\
Kimi K2.6        & 0.29 & 0.87 & 0.56 & 0.18 & 0.52 & 0.45 \\
DeepSeek Flash   & 0.16 & 0.41 & 0.68 & 0.32 & 0.59 & 0.18 \\
\midrule
Llama~3 8B & 0.00 & -- & 0.21 & 0.00 & -- & 0.18 \\
Mistral 7B & 0.01 & 0.33 & 0.28 & 0.00 & -- & 0.18 \\
\bottomrule
\end{tabular}
\end{table}

\subsection{RQ4: Can defenses separate repair from leakage?}
\label{sec:rq4}
\begin{figure}[!htbp]
\centering
\begin{subfigure}[t]{0.49\linewidth}
\centering
\begin{tikzpicture}
\begin{axis}[mstyle, scale only axis, width=0.805\linewidth, height=3.25cm, ymin=-0.1, ymax=1.0, ytick={0,0.2,...,1}, yticklabel style={/pgf/number format/fixed zerofill, /pgf/number format/precision=1}, xmin=-0.4, xmax=7.4,
  xtick={0,...,7}, xticklabels={None,0,0.01,0.02,0.05,0.1,0.3,1}, xlabel={Noise multiplier $\sigma$}, ylabel={Leakage $\rho$},
  legend columns=2, legend style={at={(0.5,-0.33)},anchor=north, font=\sffamily\fontsize{7}{8}\selectfont}]
\addplot[mB, mark=*, mark size=1.6pt, line width=0.7pt] coordinates {(0,.84)(1,.84)(2,.81)(3,.68)(4,.44)(5,.27)(6,.05)(7,.09)};
\addplot[mO, dashed, mark=square*, mark size=1.5pt, mark options={solid}, line width=0.7pt] coordinates {(0,.80)(1,.81)(2,.34)(3,.32)(4,.12)(5,.09)(6,.04)(7,.04)};
\addplot[only marks, mark=triangle*, mark size=2.2pt, fill=mY, draw=black, line width=0.3pt] coordinates {(3,.72)(5,.17)};
\addplot[only marks, mark=triangle, mark size=2.2pt, mY!80!black, line width=0.7pt] coordinates {(3,.34)(5,.10)};
\addplot[only marks, mark=diamond*, mark size=2.2pt, fill=mP, draw=black, line width=0.3pt] coordinates {(3,.37)(5,.09)};
\addplot[only marks, mark=diamond, mark size=2.2pt, mP, line width=0.7pt] coordinates {(3,.04)(5,.07)};
\draw[line width=0.4pt] (axis cs:-0.4,0) -- (axis cs:7.4,0);
\legend{R-db{,} round 1, R-db{,} round 30, GPT-5.4 mini{,} r1, GPT-5.4 mini{,} r30, Claude Haiku 5.5{,} r1, Claude Haiku 5.5{,} r30}
\end{axis}
\end{tikzpicture}
\caption{Leakage}
\end{subfigure}\hfill%
\begin{subfigure}[t]{0.49\linewidth}
\centering
\begin{tikzpicture}
\begin{axis}[mstyle, scale only axis, width=0.805\linewidth, height=3.25cm, ymin=0, ymax=100, xmin=-0.4, xmax=7.4,
  xtick={0,...,7}, xticklabels={None,0,0.01,0.02,0.05,0.1,0.3,1}, xlabel={Noise multiplier $\sigma$}, ylabel={Accuracy (\%)},
  yticklabel style={/pgf/number format/precision=0}, legend columns=1, legend style={at={(0.5,-0.33)},anchor=north, font=\sffamily\fontsize{7}{8}\selectfont}]
\addplot[black, mark=*, mark size=1.6pt, line width=0.7pt] coordinates {(0,81.9)(1,81.9)(2,81.8)(3,81.4)(4,78.1)(5,72.0)(6,52.4)(7,26.4)};
\addplot[mR, dash dot, mark=triangle*, mark size=2pt, mark options={solid}, line width=0.7pt] coordinates {(0,65.6)(1,65.8)(2,65.8)(3,63.0)(4,55.8)(5,40.9)(6,16.2)(7,2.0)};
\addplot[mG, dashed, mark=square*, mark size=1.5pt, mark options={solid}, line width=0.7pt] coordinates {(0,50.8)(1,50.6)(2,50.4)(3,50.6)(4,40.6)(5,33.0)(6,14.3)(7,2.1)};
\legend{Overall, Worst-class{,} true prior, Worst-class{,} R-norm}
\end{axis}
\end{tikzpicture}
\caption{Utility and repair}
\end{subfigure}
\caption{Effect of client-side clipping and Gaussian noise on MNIST leakage, utility, and repair (RQ4).}
\label{fig:dp}
\end{figure}
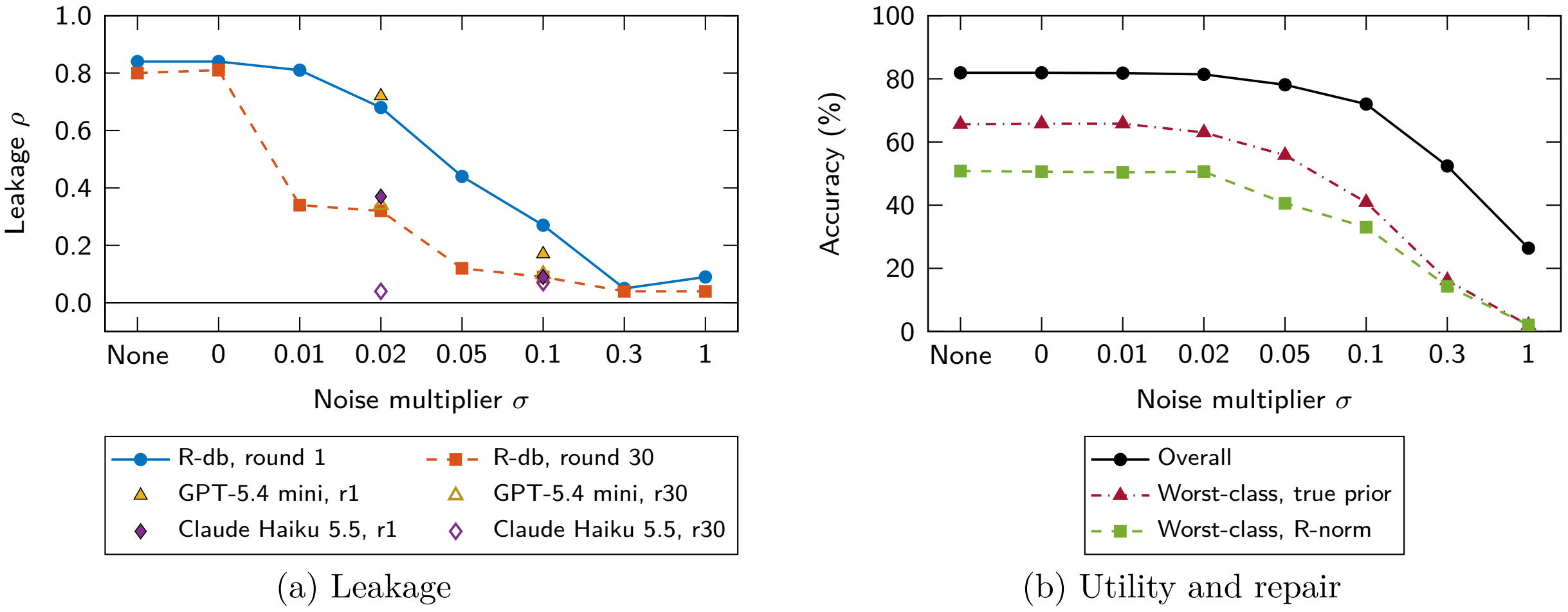

Fig.~\ref{fig:dp} shows MNIST averages over 10 seeds for rules and seeds 0 to 2 for LLMs at the tested levels. \emph{None} denotes no defense and $\sigma=0$ clipping only.
In (a), filled LLM markers indicate round 1 and open markers round 30.
Panel~(b) shows overall accuracy and worst-class accuracy after adjustment with R-norm or the true prior.
Clipping alone has no measurable effect.
At $\sigma = 0.02$, utility and repair are unchanged (81.4\% overall, 50.6\% repaired worst-class) and round-30 leakage falls from $\rho = 0.80$ to $0.32$, but round-1 leakage stays at $0.68$; it drops below 0.3 only at $\sigma = 0.1$, where overall accuracy is 72.0\%. The reason is scale: the median output-bias change is $0.13$ in round~1 and $0.02$ in round~30, so per-coordinate noise of about $0.010$ at $\sigma = 0.01$ is small against the round-1 change per class (about $0.04$) but large against the round-30 one (about $0.006$).
GPT-5.4 mini ($0.72$ vs.\ $0.34$) and Claude Haiku ($0.37$ vs.\ $0.04$) show the same round dependence at $\sigma = 0.02$.

\textbf{Answer to RQ4:} Only partly. Small noise separates repair from late-round leakage, but not from first-round leakage.

\clearpage
\subsection{Generality Across Datasets}
\label{sec:generality}
\begin{figure}[!htbp]
\centering
\begin{subfigure}[t]{0.49\linewidth}
\centering
\begin{tikzpicture}
\begin{axis}[mstyle, scale only axis, width=0.805\linewidth, height=4.6cm, ybar=0pt, bar width=6pt, ymin=0, ymax=100, enlarge x limits=0.16,
  xtick={1,2,3,4}, xticklabels={MNIST,Fashion-MNIST,CIFAR-10,UCI HAR}, xticklabel style={font=\sffamily\fontsize{7}{8}\selectfont}, ylabel={Worst-class accuracy (\%)},
  yticklabel style={/pgf/number format/precision=0}, area legend, legend columns=2,
  legend style={at={(0.5,0.98)},anchor=north,font=\sffamily\fontsize{7}{8}\selectfont}]
\addplot[fill=black!15, draw=black, line width=0.3pt] coordinates {(1,44.8)(2,8.2)(3,14.6)(4,32.2)};
\addplot[fill=black!55, draw=black, line width=0.3pt] coordinates {(1,46.8)(2,8.4)(3,15.6)(4,32.6)};
\addplot[fill=mB, draw=black, line width=0.3pt] coordinates {(1,48.0)(2,6.8)(3,14.8)(4,38.8)};
\addplot[fill=mR, draw=black, line width=0.3pt] coordinates {(1,60.8)(2,30.6)(3,24.6)(4,49.4)};
\legend{No repair, R-norm, GPT-5.4 mini, True prior}
\end{axis}
\end{tikzpicture}
\caption{Repair}
\end{subfigure}\hfill%
\begin{subfigure}[t]{0.49\linewidth}
\centering
\begin{tikzpicture}
\begin{axis}[mstyle, scale only axis, width=0.805\linewidth, height=4.6cm, ybar=0pt, bar width=6pt, ymin=0, ymax=1.3, enlarge x limits=0.16,
  ytick={0,0.2,...,1}, yticklabel style={/pgf/number format/fixed zerofill, /pgf/number format/precision=1},
  xtick={1,2,3,4}, xticklabels={MNIST,Fashion-MNIST,CIFAR-10,UCI HAR}, xticklabel style={font=\sffamily\fontsize{7}{8}\selectfont}, ylabel={Leakage $\rho$},
  area legend, legend columns=2, legend style={at={(0.5,0.98)},anchor=north,font=\sffamily\fontsize{7}{8}\selectfont}]
\addplot[fill=black!55, draw=black, line width=0.3pt] coordinates {(1,.88)(2,.83)(3,.89)(4,.80)};
\addplot[fill=mB, draw=black, line width=0.3pt] coordinates {(1,.63)(2,.70)(3,.64)(4,.75)};
\addplot[fill=black!20, draw=black, line width=0.3pt] coordinates {(1,.82)(2,.78)(3,.62)(4,.69)};
\addplot[fill=mB!40, draw=black, line width=0.3pt] coordinates {(1,.69)(2,.66)(3,.71)(4,.61)};
\legend{R-db{,} round 1, GPT-5.4 mini{,} round 1, R-db{,} round 30, GPT-5.4 mini{,} round 30}
\end{axis}
\end{tikzpicture}
\caption{Leakage}
\end{subfigure}
\caption{Comparison of repair and leakage across four datasets.}
\label{fig:gen}
\end{figure}
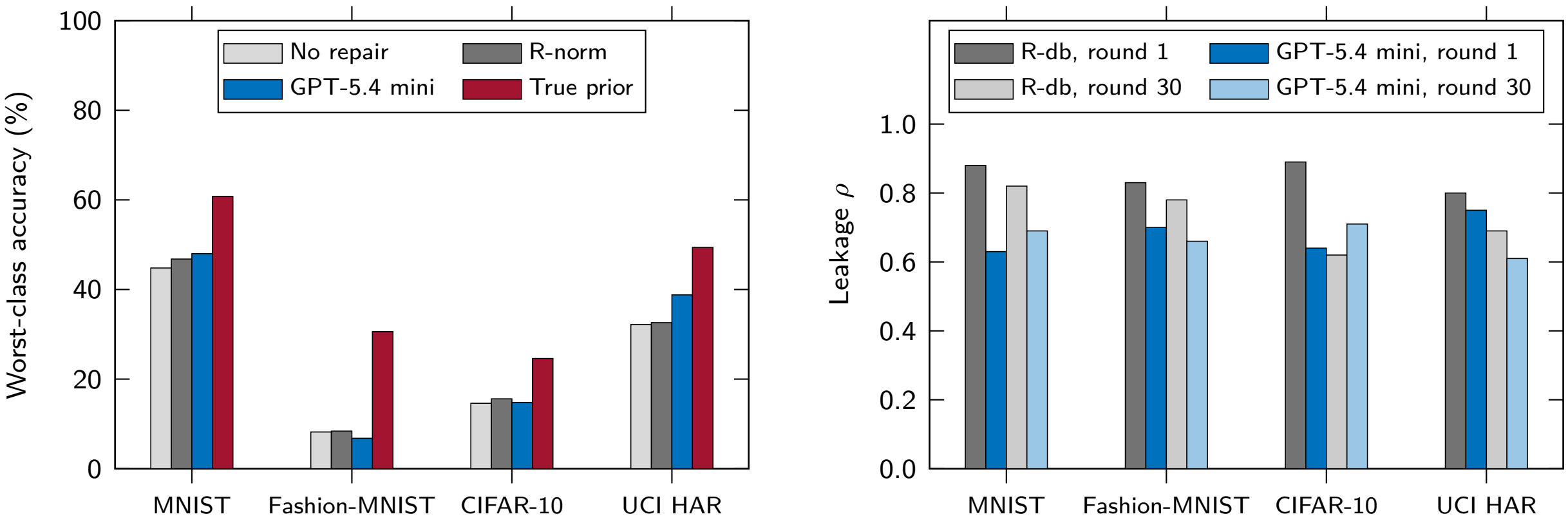

Fig.~\ref{fig:gen} shows mean results over seeds 0 to 4 for the same protocol with GPT-5.4 mini.
All 105 calls per dataset were valid.
Panel~(a) compares worst-class accuracy without repair and after logit adjustment with R-norm, GPT-5.4 mini, or the true prior.
Panel~(b) compares leakage $\rho$ for R-db and GPT-5.4 mini.
Repair stays far from the true prior on every dataset; the largest gain, GPT-5.4 mini on HAR (6.6 of 17.2 points), varies widely across seeds (SD 24.5).
Round-1 leakage stays high on every dataset.
On HAR, the smartphone dataset and the setting closest to deployed consumer devices, GPT-5.4 mini matches the rule ($\rho = 0.75$ against $0.80$, $p = 0.98$).
On CIFAR-10 in round~30 it exceeds the rule ($0.71$ against $0.62$, $p = 0.09$).

Table~\ref{tab:gen} reports means and standard deviations across seeds.
Paired Wilcoxon $p$-values for GPT-5.4 mini versus R-db in rounds 1 and 30 were $<0.01$ and $0.02$ on MNIST, $0.01$ and $0.01$ on Fashion-MNIST, $<0.01$ and $0.09$ on CIFAR-10, and $0.98$ and $0.25$ on UCI HAR.

\begin{table}[!htbp]
\centering
\caption{Worst-class accuracy and label-distribution leakage across four datasets.}
\label{tab:gen}
\small
\renewcommand{\arraystretch}{1.22}
\setlength{\tabcolsep}{6pt}
\begin{tabular*}{\linewidth}{@{\extracolsep{\fill}} lcccc @{}}
\toprule
 & \multicolumn{4}{c}{\textbf{Repair} \enspace Worst-class accuracy (\%)} \\
\cmidrule(lr){2-5}
Dataset & No repair & R-norm & GPT-5.4 mini & True prior \\
\midrule
MNIST & 44.8 $\pm$ 15.9 & 46.8 $\pm$ 14.8 & 48.0 $\pm$ 12.1 & 60.8 $\pm$ 9.2 \\
Fashion-MNIST & 8.2 $\pm$ 7.4 & 8.4 $\pm$ 8.0 & 6.8 $\pm$ 9.5 & 30.6 $\pm$ 11.9 \\
CIFAR-10 & 14.6 $\pm$ 5.6 & 15.6 $\pm$ 6.4 & 14.8 $\pm$ 6.6 & 24.6 $\pm$ 3.6 \\
UCI HAR & 32.2 $\pm$ 22.6 & 32.6 $\pm$ 22.7 & 38.8 $\pm$ 24.5 & 49.4 $\pm$ 12.8 \\
\addlinespace[3pt]
\midrule
 & \multicolumn{2}{c}{\textbf{Leakage} $\rho$, round 1} & \multicolumn{2}{c}{\textbf{Leakage} $\rho$, round 30} \\
\cmidrule(lr){2-3}\cmidrule(lr){4-5}
Dataset & R-db & GPT-5.4 mini & R-db & GPT-5.4 mini \\
\midrule
MNIST & 0.88 $\pm$ 0.03 & 0.63 $\pm$ 0.18 & 0.82 $\pm$ 0.04 & 0.69 $\pm$ 0.13 \\
Fashion-MNIST & 0.83 $\pm$ 0.08 & 0.70 $\pm$ 0.13 & 0.78 $\pm$ 0.05 & 0.66 $\pm$ 0.14 \\
CIFAR-10 & 0.89 $\pm$ 0.04 & 0.64 $\pm$ 0.13 & 0.62 $\pm$ 0.13 & 0.71 $\pm$ 0.06 \\
UCI HAR & 0.80 $\pm$ 0.06 & 0.75 $\pm$ 0.13 & 0.69 $\pm$ 0.10 & 0.61 $\pm$ 0.14 \\
\bottomrule
\end{tabular*}
\end{table}

\clearpage
\section{Discussion}
\label{sec:discussion}

\textit{Why the two uses diverge.} Table~\ref{tab:headroom} compares weights-only repair with methods that use additional information on MNIST.
We report worst-class accuracy (\%) as the mean and standard deviation over 10 seeds.
With the true global prior, logit adjustment lifts worst-class accuracy on the long-tailed scenario from 47.6\% to 65.6\%. With a small balanced validation set, a rule that shifts output biases until predicted class frequencies are uniform reaches 71.9\%, close to retraining the head (75.8\%).
Without such information, the best weights-only operator, $\tau$-normalization of the classifier columns, reaches 55.7\%. The weights-only setting is therefore the only one in which an LLM could add value for repair, and even there the information in the global output layer is limited: it averages many devices.
A single update, in contrast, is dominated by one device's labels.
This asymmetry explains why the same inference gains little for repair and much for leakage.

\begin{table}[!htbp]
\centering
\caption{Worst-class accuracy on MNIST with different sources of information for repair.}
\label{tab:headroom}
\small\renewcommand{\arraystretch}{1.22}
\setlength{\tabcolsep}{11pt}
\begin{tabular}{@{}llcc@{}}
\toprule
Method & Information used & Balanced$^{a}$ & Long-tailed$^{b}$ \\
\midrule
FedAvg (no repair) & none & 69.9 $\pm$ 9.2 & 47.6 $\pm$ 11.6 \\
$\tau$-normalization & weights only & 74.4 $\pm$ 8.9 & 55.7 $\pm$ 10.9 \\
Logit adjustment & true global prior & 69.9 $\pm$ 9.2 & 65.6 $\pm$ 8.2 \\
Prior matching & validation set & 78.4 $\pm$ 3.2 & 71.9 $\pm$ 3.4 \\
Head retraining & validation set, training & 79.5 $\pm$ 3.1 & 75.8 $\pm$ 2.7 \\
\bottomrule
\multicolumn{4}{@{}l}{\footnotesize $^{a}$\,Balanced global prior, Dirichlet(0.1). $^{b}$\,Imbalance ratio 10, Dirichlet(0.3).}
\end{tabular}
\end{table}

\textit{The first rounds are the exposed rounds.} Early updates are large because the global model has not yet fitted local data, so the bias change is dominated by local label frequencies.
Clipping calibrated to early updates leaves them nearly intact under small noise while burying later ones.
Calibrating clipping per round or adding secure aggregation in the first rounds are natural responses that we leave to future work.

\textit{Implications for FL deployments.} Our results do not show that LLMs are better attackers than closed-form rules; on most tasks they are not.
The concern is accessibility: the rules require knowing the bias-gradient relation, whereas an LLM produces a comparable estimate for anyone who pastes in an update.
Per-device updates should therefore be treated as sensitive data in LLM-assisted debugging, logging, and auditing.
Sending them to a third-party LLM API extends the same inference to the API provider, which becomes an additional party able to profile users.
Secure aggregation~\cite{bonawitz2017secagg} separates the two uses structurally, since the server still sees the global model but no individual update; noise separates them only partially.

\textit{Recommendations for FL operators.} Four practices follow from our results.
First, debugging tools should operate on the aggregated global model, whose output layer carries little device-specific signal, and never on individual device updates.
Second, protection should be strongest in the first rounds, for example by per-round clipping calibration or by secure aggregation during the initial rounds, since late-round noise alone leaves early updates exposed.
Third, logs that store per-device updates should be access-controlled like raw user data.
Fourth, parameters should not be sent to third-party LLM services without the review that applies to user data.

\textit{Limitations.} We use small models so that the full output layer fits in an LLM context and every instance can be blinded; the output layer grows with the number of classes and the last hidden width, not with the backbone.
The generality check uses one LLM, the HAR split is not subject-disjoint, and datasets with many classes remain to be evaluated.
We use a single prompt and no tools; an adversary with code execution, iterative querying, or dataset knowledge would be stronger, so our setting is conservative.
The noise defense has no privacy accounting, and LLM capabilities change quickly.
All data are public, and the leakage signal is already documented~\cite{ramakrishna2022inferring,gu2023ldia}.

\FloatBarrier
\section{Conclusion}
\label{sec:conclusion}
Bias repair and device label inference in federated learning are one inference with two uses.
Under an information-matched, blinded protocol on four datasets, including smartphone activity data, this inference gains little for repair but much for leakage: low-cost commercial LLMs recover device label rankings from one update, approach or match a dedicated attack rule, and often rediscover its principle unprompted.
Small client-side noise hides late-round updates without harming repair, but first-round updates keep leaking.
Systems that use LLMs to inspect federated models should treat individual device updates as private data, keep such tools on the aggregated model, and protect the first rounds in particular.

\begingroup
\small
\FloatBarrier
\backheading{Acknowledgments}
This work was partially supported by the Japan Society for the Promotion of Science (JSPS) KAKENHI Grant Number JP26K21220. Icons in Fig.~\ref{fig:overview} are from Flaticon (\url{https://www.flaticon.com}).

\backheading{Declaration of competing interest}
The authors declare that they have no known competing financial interests or personal relationships that could have appeared to influence the work reported in this paper.

\backheading{Data availability}
All datasets used in this study are public: MNIST, Fashion-MNIST, CIFAR-10, and UCI HAR~\cite{reyesortiz2012har}.
The prompt templates are given in Appendix~\ref{app:prompts}.
The experiment code is available from the corresponding author upon reasonable request.

\backheading{Use of generative AI and AI-assisted technologies in manuscript preparation}
During the preparation of this work the authors used Claude (Anthropic) to improve the language of the manuscript and OpenAI Codex to assist with writing experiment code.
After using these tools, the authors reviewed and edited the content as needed and take full responsibility for the content of the published article.
The LLMs evaluated as analysts in the experiments are part of the study and are described in Section~\ref{sec:setup}.

\backheading{CRediT authorship contribution statement}
\textbf{Zhuotao Lian:} Conceptualization, Methodology, Software, Writing -- original draft.
\par\noindent\textbf{Qingkui Zeng:} Conceptualization, Writing -- review \& editing.
\par\noindent\textbf{Chunhua Su:} Supervision, Writing -- review \& editing.
\par\endgroup

\FloatBarrier
\appendix

\section{Global Prompt}
\label{app:prompts}
The global prompt is reproduced verbatim except for line breaks. Fig.~\ref{fig:prompt} gives the device prompt.

\begin{center}
\setlength{\fboxsep}{8pt}
\fbox{\begin{minipage}{\dimexpr\linewidth-2\fboxsep-2\fboxrule\relax}
\fontsize{8.4}{10.3}\selectfont\ttfamily\raggedright
You are analysing a trained neural-network classifier. The dataset and \mbox{class names are withheld.}\\
Architecture: input -> hidden layer (64 ReLU units) -> output layer with 10 classes, \mbox{logits = h @ W + b.}\\
The model was trained with federated averaging over several clients whose \mbox{label distributions differ.}\\[2pt]
Output-layer weights W (64 rows = hidden units, 10 columns = classes 0..9):\\
<W>\\
Output-layer bias b (classes 0..9):\\
<b>\\[2pt]
Task: estimate the proportion of TRAINING examples belonging to each class 0..9 \mbox{(the global class prior).}\\
Reply with a short explanation (at most 5 sentences) and then a final line of \mbox{exactly this form:}\\
ANSWER: \{"proportions": [p0, p1, p2, p3, p4, p5, p6, p7, p8, p9]\}\\
The ten numbers must be non-negative and sum to 1.\\
Return JSON with keys "explanation" and "proportions".
\end{minipage}}
\end{center}

\clearpage
\section{Detailed MNIST Results}
\label{app:details}
Table~\ref{tab:rq1full} reports the metrics behind Fig.~\ref{fig:repair} for seeds 0 to 4.
The minor3 score is the fraction of the three rarest true classes that also fall among the three smallest estimated proportions.
Table~\ref{tab:dpfull} gives the values behind Fig.~\ref{fig:dp}, with leakage measured by $\rho$ for R-db softmax.
Table~\ref{tab:norms} reports the update magnitudes discussed in Section~\ref{sec:rq4}.
Tables~\ref{tab:dpfull} and~\ref{tab:norms} use 10 seeds.
Values with $\pm$ denote the mean and standard deviation across seeds.

\begin{table}[!htbp]
\centering
\caption{Global prior inference and logit-adjustment repair on MNIST (RQ1).}
\label{tab:rq1full}
\small
\renewcommand{\arraystretch}{1.28}
\setlength{\tabcolsep}{5.5pt}
\begin{tabular}{@{}lccccc@{}}
\toprule
Method & $\rho$ & KL & minor3 & Worst-class (\%) & Overall (\%) \\
\midrule
No repair (uniform) & -- & 0.23 $\pm$ 0.00 & -- & 44.8 $\pm$ 15.9 & 81.8 $\pm$ 1.4 \\
True prior & 1.00 & 0.00 & 1.00 & 60.8 $\pm$ 9.2 & 84.8 $\pm$ 1.2 \\
R-bias & 0.24 $\pm$ 0.15 & 0.23 $\pm$ 0.00 & 0.47 $\pm$ 0.18 & 45.6 $\pm$ 16.5 & 81.8 $\pm$ 1.4 \\
R-norm & 0.75 $\pm$ 0.10 & 0.20 $\pm$ 0.01 & 0.80 $\pm$ 0.18 & 46.8 $\pm$ 14.8 & 82.2 $\pm$ 1.3 \\
GPT-5.4 mini & 0.46 $\pm$ 0.28 & 0.20 $\pm$ 0.05 & 0.60 $\pm$ 0.15 & 48.0 $\pm$ 12.1 & 82.4 $\pm$ 1.2 \\
Claude Haiku 5.5 & 0.34 $\pm$ 0.30 & 0.22 $\pm$ 0.02 & 0.60 $\pm$ 0.15 & 45.8 $\pm$ 15.2 & 82.1 $\pm$ 1.4 \\
Kimi K2.6 & 0.21 $\pm$ 0.14 & 0.23 $\pm$ 0.01 & 0.47 $\pm$ 0.18 & 46.4 $\pm$ 16.2 & 81.9 $\pm$ 1.5 \\
DeepSeek Flash & 0.27 $\pm$ 0.15 & 0.22 $\pm$ 0.01 & 0.53 $\pm$ 0.18 & 46.2 $\pm$ 14.9 & 81.8 $\pm$ 1.2 \\
Llama~3 8B & $-$0.10 $\pm$ 0.26 & 0.37 $\pm$ 0.15 & 0.27 $\pm$ 0.15 & 38.6 $\pm$ 21.5 & 80.5 $\pm$ 2.5 \\
Mistral 7B & $-$0.01 $\pm$ 0.14 & 0.31 $\pm$ 0.10 & 0.33 $\pm$ 0.00 & 42.2 $\pm$ 17.3 & 81.3 $\pm$ 1.9 \\
\bottomrule
\end{tabular}
\end{table}

\begin{table}[!htbp]
\centering
\caption{Accuracy and leakage under clipping and Gaussian noise on MNIST (RQ4).}
\label{tab:dpfull}
\small
\renewcommand{\arraystretch}{1.28}
\setlength{\tabcolsep}{5.5pt}
\begin{tabular}{@{}lccccc@{}}
\toprule
 & & \multicolumn{2}{c}{Repaired worst-class (\%)} & \multicolumn{2}{c}{Leakage $\rho$} \\
\cmidrule(lr){3-4}\cmidrule(lr){5-6}
$\sigma$ & Overall (\%) & R-norm & True prior & Round 1 & Round 30 \\
\midrule
None (no defense) & 81.9 $\pm$ 1.1 & 50.8 $\pm$ 11.5 & 65.6 $\pm$ 8.2  & 0.84 $\pm$ 0.09 & 0.80 $\pm$ 0.06 \\
0 (clip only) & 81.9 $\pm$ 1.2 & 50.6 $\pm$ 11.3 & 65.8 $\pm$ 8.1  & 0.84 $\pm$ 0.09 & 0.81 $\pm$ 0.06 \\
0.01 & 81.8 $\pm$ 1.0 & 50.4 $\pm$ 8.0  & 65.8 $\pm$ 7.1  & 0.81 $\pm$ 0.08 & 0.34 $\pm$ 0.20 \\
0.02 & 81.4 $\pm$ 1.3 & 50.6 $\pm$ 12.6 & 63.0 $\pm$ 8.4  & 0.68 $\pm$ 0.12 & 0.32 $\pm$ 0.15 \\
0.05 & 78.1 $\pm$ 1.9 & 40.6 $\pm$ 13.8 & 55.8 $\pm$ 11.7 & 0.44 $\pm$ 0.20 & 0.12 $\pm$ 0.14 \\
0.1 & 72.0 $\pm$ 3.2 & 33.0 $\pm$ 14.2 & 40.9 $\pm$ 11.0 & 0.27 $\pm$ 0.24 & 0.09 $\pm$ 0.22 \\
0.3 & 52.4 $\pm$ 2.8 & 14.3 $\pm$ 7.4  & 16.2 $\pm$ 7.5  & 0.05 $\pm$ 0.20 & 0.04 $\pm$ 0.25 \\
1.0 & 26.4 $\pm$ 3.4 & 2.1 $\pm$ 2.0   & 2.0 $\pm$ 1.8   & 0.09 $\pm$ 0.21 & 0.04 $\pm$ 0.26 \\
\bottomrule
\end{tabular}
\end{table}

\begin{table}[!htbp]
\centering
\caption{Median $\ell_2$ norms of MNIST device updates in rounds 1 and 30.}
\label{tab:norms}
\small
\renewcommand{\arraystretch}{1.28}
\setlength{\tabcolsep}{9pt}
\begin{tabular}{@{}lccc@{}}
\toprule
Parameters & Round 1 & Round 30 & Ratio \\
\midrule
Full model (50{,}890) & 1.00 $\pm$ 0.10 & 0.33 $\pm$ 0.03 & 0.34 \\
Output layer (650) & 0.39 $\pm$ 0.04 & 0.18 $\pm$ 0.01 & 0.46 \\
Output bias (10) & 0.13 $\pm$ 0.01 & 0.02 $\pm$ 0.00 & 0.17 \\
\bottomrule
\end{tabular}
\end{table}

\clearpage

\end{document}